%% file: massfun2.tex
\documentclass[12pt,preprint]{aastex}
\usepackage{amsmath}

\newcommand{\bdv}[1]{\mbox{\boldmath$#1$}}

\def\max{{\rm max}}

\def\rel{{\rm rel}}

\def\e{{\rm E}}

\def\bmu{{\bdv\mu}}

\begin{document}
\title{Prospects for Planet Mass Function from the 2016-2019 KMTNet Sample}

\input author.tex

\begin{abstract}

  I systematically evaluate the prospects for measuring the
  microlensing planet mass function by obtaining host masses for the
  great majority of the 88 planets in the 2016--2019 KMTNet
  AnomalyFinder sample with dwarf and sub-giant source stars, using
  the \citet{ob05169bat} method of separately imaging the host and
  source in late-time adaptive optics (AO) observations.  Because the
  planet/host mass ratios are generally well-determined for this
  sample, the host-mass measurements directly yield the planet masses.
  I show that only $\sim 7$ of these 88 planets will be very difficult
  or impossible to measure on reasonable timescales.  Of the remaining
  81, 70 can be measured with Keck, leaving only 11 that will require
  observations with the European Extremely Large Telescope (EELT),
  with expected first light circa 2030.
  
\end{abstract}

\keywords{gravitational lensing: micro}

\section{{Introduction}
  \label{sec:intro}}

Up until now, statistical studies of microlensing planets have been
limited to measuring the planet/host mass-ratio function, because (in
the overwhelming majority of cases) the microlensing light-curve
analysis returns only the planet/host mass ratio, $q$, and not the
planet mass itself.  A decade ago, \citet{ob05169bat} and
\citet{ob05169ben} pioneered the systematic measurement of individual planet
masses, by obtaining late-time high-resolution images of the source
and host stars after they had sufficiently separated, in these two
cases, using Keck adaptive optics (AO) and the {\it Hubble Space
  Telescope (HST)}, respectively.  The initial pace of such
measurements was exceedingly slow for two reasons.  First, the typical
wait times for the host to adequately separate from the source, even
with Keck AO, is typically of order 10 years.  Second, a decade before
this first measurement, microlensing planets were being discovered only
at a rate of one or two per year.

For example, at the time that I systematically examined this method
\citep{masada}, there were only six such measurements.  The overall
point of that paper was to frame the challenges to applying this
method to measuring the planet mass function based on the statistical
sample then being assembled by the Korea Microlensing Telescope Network
(KMTNet, \citealt{kmtnet}) via its systematic AnomalyFinder \citep{ob191053}
search for planets.  This AnomalyFinder search
subsequently served as the basis for a measurement of the
planet/host mass-ratio function \citep{ob160007} using a 63-planet subset
of the 2016--2019 AnomalyFinder sample.

Perhaps overly impressed by the dauntingly slow pace of planet mass
measurements, I implicitly (and to a certain extent, explicitly) assumed
that real progress could only be made toward this goal after AO observations
on the 39m European Extremely Large Telescope (EELT) became possible, which
would have $\sim 4$ times better resolution than the 10m Keck telescope,
implying $\sim 4$ times shorter wait times.

In this context, the recent ``pilot study'' of \citet{2022prime} had
unexpected implications for preparations to measure the planet mass function.

\subsection{{Overview of the \citet{2022prime} ``Pilot Study''}
  \label{sec:ryu}}

For each year of KMTNet observations, there are two papers that
systematize and complete the search for all the AnomalyFinder planets,
one for the
Prime fields and one for the Subprime fields.  In all cases to date,
each of these papers has presented a summary table of these
detections.  For the case of the 2022 Prime field paper,
\citet{2022prime} modified this table to place greater emphasis on
preparations for measuring the planet mass function.  In particular,
their Table~15 gave estimates for the dereddened $K_0$ fluxes for both
the lens and source of each planetary event, and hence for (the
logarithm of) their flux ratio: $\Delta K_0=K_{L,0}-K_{S,0}$.  And
for each event, they also gave an estimate of the lens-source relative
proper motion, $\mu_\rel$.  If these estimates were approximately
accurate (see below), they would allow one to predict when the lens
and source could first be separately resolved, which would enable a
host mass measurement (assuming access to a given telescope and
instrument).

Among these three quantities, $K_{S,0}$, $K_{L,0}$, and $\mu_\rel$, only the
first could be consistently and accurately predicted (by combining the
values of $I_{S,0}$ and $(V-I)_{S,0}$ reported by the discovery papers
with the $VIK$ color-color relations of \citealt{bb88}).  \citet{2022prime}
derived $K_{L,0}$ from the Bayesian median estimates of the mass, $M$, and
distance to the lens, $D_L$, together with the mass $K$-band luminosity relation
of \citet{benedict16}.  For 70\% of the hosts, $\mu_\rel$ had been
measured in the discovery papers, and for the remainder, \citet{2022prime}
made a Bayesian estimate.

To assess the minimum separation required for lens-source resolution,
\citet{2022prime} plotted (their Figure 16) the (logarithm of the) flux
ratio, $\Delta K$, against the lens-source separation (in FWHM) for
17 different planetary events published by the group led by
J.-P.~Beaulieu and D.P.~Bennett, based on AO $K$-band observations with Keck.
They then constructed an ``envelope function'' from the six of these events
that most ``pushed the envelope'' of what was possible, but were still
successful.

\citet{2022prime} then asked what fraction of their sample would be
accessible to mass measurements by Keck before EELT first light (circa 2030),
what fraction would be accessible only to EELT, and what fraction
would not be accessible to either telescope (due to high lens-source
contrast ratio and/or small lens-source separation).

Of greater immediate interest, they also asked what these percentages would be
in 2036 because this wait time (2022 to 2036) corresponds to the wait
time between 2016 (the first year of regular KMTNet observations) and 2030
(putative EELT first light).  As they argued, these earlier events would
almost certainly be the main immediate focus for Keck and/or EELT mass
measurements, just as the first application of this method
\citep{ob05169bat,ob05169ben} was to OGLE-2005-BLG-169, i.e., the fourth
microlensing planet.

One of their conclusions was very much expected: essentially all the
events with giant-star sources would have contrast ratios that were too
high for a mass measurement on any reasonable timescale.  Their conclusion
was that these giant-source events should simply be excluded from the
mass-function measurement.  Being a purely objective selection criterion,
this would not affect the statistical soundness of the mass-function
study (although, in principle, it might require that this selection
be explicitly modeled).

Much more surprising (at least to me) was their conclusion that for a
14-year wait time (e.g., 2016 to 2030), the great majority of the
remaining events would be accessible to Keck and would not require EELT.
Hence, it might be possible to ``mostly complete'' the ground work for
a planet mass function measurement (based on 2016--2019 events) prior to
EELT first light, and just rely on EELT for the small remaining fraction
of non-giant-source events.

They therefore advocated a comprehensive extension of their technique to
the 2016--2019 KMTNet AnomalyFinder sample, with two goals.  First, to
determine whether their suggestion of a ``mostly Keck-based'' mass-function
measurement was correct and, second, to identify
any relevant issues that could be extracted from this much larger
sample.

\begin{figure}
  centering
  \includegraphics[width=0.8\linewidth]{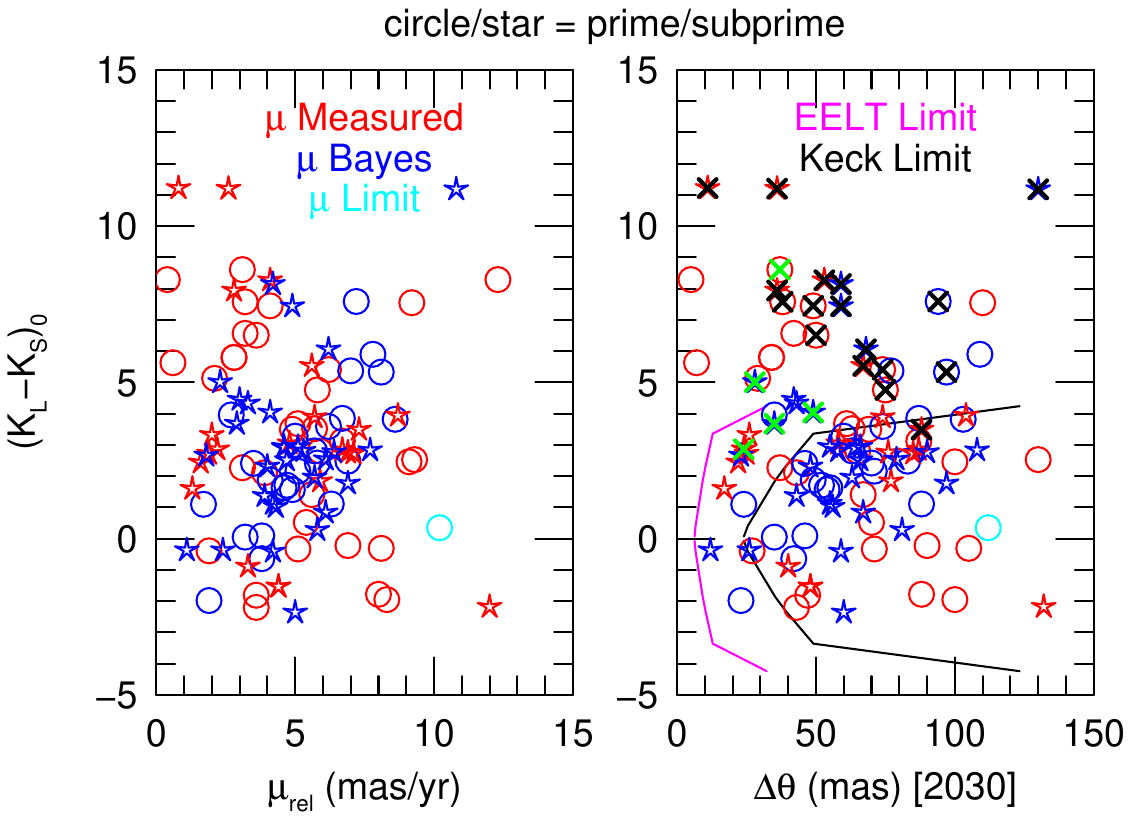}
\caption{Left Panel: Expected lens-source contrast ratio (in $\Delta K_0$
  magnitudes) versus lens-source relative proper motion, $\mu_\rel$,
  for the complete sample of prime (circles) and subprime (stars) 2016--2019
  KMTNet AnomalyFinder planets.  Measured (red), Bayesian (blue), and
  lower-limit (cyan) $\mu_\rel$ are indicated by color.  Right Panel:
  $\Delta K_0$ versus angular separation expected in 2030.  The
  detection ``envelope'' (derived by \citealt{2022prime}) is delineated
  for 2030 observation from Keck (black) and EELT
  (magenta).  Giant-star sources are superposed by crosses, including green
  for lower-branch giants and black for others.}
\label{fig:muk}
\end{figure}

\section{{Data}
  \label{sec:data}}

I therefore begin by assembling all the AnomalyFinder planets from
2016--2019 in Tables~\ref{tab:all2016events}--\ref{tab:all2019events}
(in Appendix~\ref{sec:append})
in strict analogy to Table~15 of \citet{2022prime}.  I choose those
events judged to be likely to enter a statistical sample by the authors
of the eight summary papers, i.e.,
\citet{ob161850,ob161598} for 2016,
\citet{ob171777} and \citet{kb170849} for 2017,
\citet{ob180932} and \citet{ob180298} for 2018, and
\citet{kb192974} and \citet{kb191216} for 2019.
For each year, these references are in the order of (Prime, Subprime).

The first two columns give the event name and the KMT name.  The next two
give the logarithm of the planet/host mass ratio, $\log q$,
and the normalized planet-host separation, $s$, of the lowest $\chi^2$
solution.  The next three columns delineate the calculation of the
lens-source contrast ratio, as described in Section~\ref{sec:ryu}.
The penultimate column is the lens-source relative proper motion, $\mu_\rel$,
which is written in boldface for the case of Bayesian estimates.  In a
few cases, when $\mu_\rel$ was not measured but the lower limit was
sufficiently strong, this limit is the entry and is accompanied by
an inequality symbol.  The final column is a journal reference.  In almost
all cases this is to the discovery paper, but in a few it is to a
subsequent paper that clarifies issues related to the discovery.  The key
steps on the construction of these tables are given in Section~\ref{sec:ryu}.
The reader may consult \citet{2022prime} for some further nuances.
The left panel of Figure~\ref{fig:muk} shows the ensemble of planet hosts that
are listed in Tables~\ref{tab:all2016events}--\ref{tab:all2019events}
(in Appendix~\ref{sec:append}).

\section{{Analysis}
  \label{sec:analysis}}

\begin{figure}
  \centering
    \includegraphics[width=0.8\linewidth]{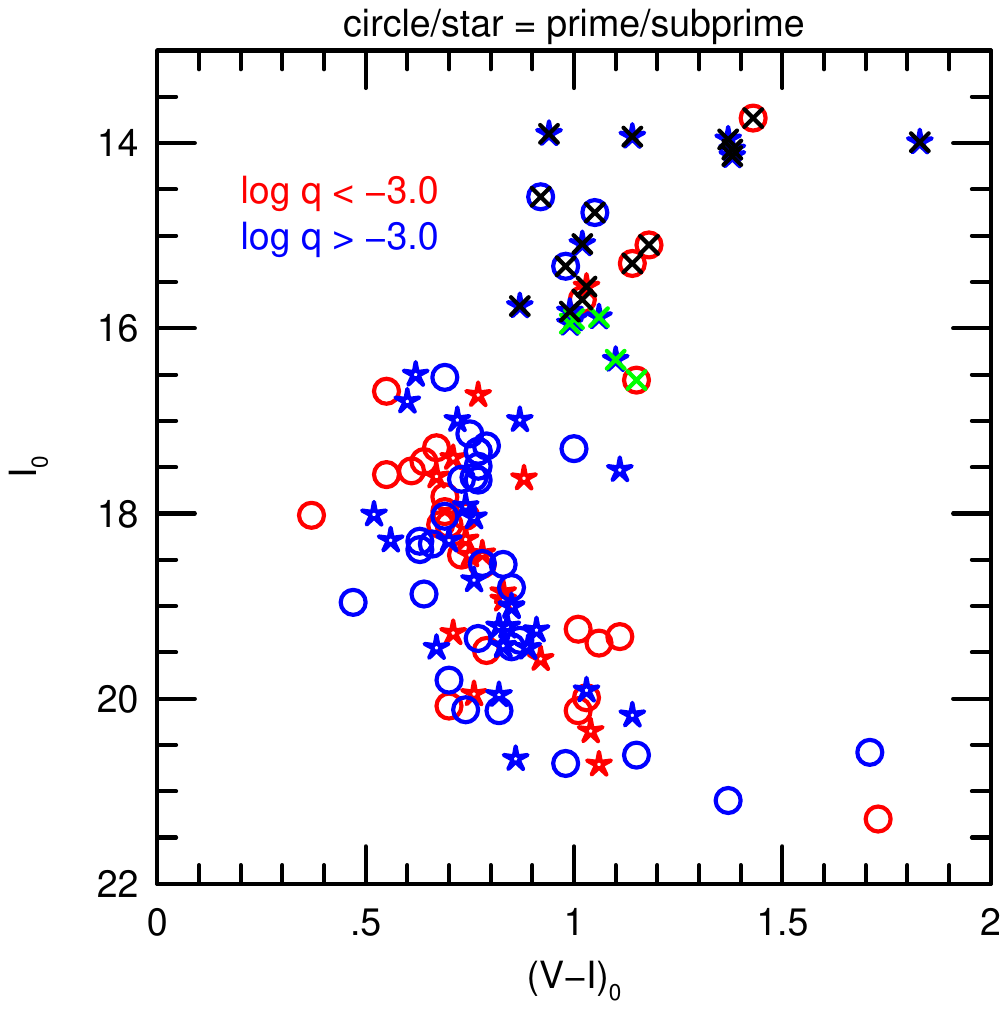}
\caption{Color-magnitude diagram for all planetary events shown
  in Figure~\ref{fig:muk}.  Point types are the same as that figure,
  but the color scheme is different: $\log q<-3$ (red) and
  $\log q>-3$ (blue).  In the Subprime fields (stars), there are 2.5 times
  more high-$q$ planets (blue) than low-$q$ planets (red).
}
\label{fig:cmd}
\end{figure}

The right panel of Figure~\ref{fig:muk} shows the expected separation
of these planet hosts in 2030, i.e., the year of anticipated first
light for EELT. The ``envelope functions'' derived by
\citet{2022prime} are shown for observations by Keck (black) and EELT
(magenta) for observations in that year.  Based on their ``pilot
study'', \citet{2022prime} had suggested to eliminate all giant-star
sources from the sample because the overwhelming majority of these
could not yield mass measurements on any reasonable time scale.
However, contrary to their experience, I found that, in this much
larger sample, several such giant-star events fell within (or close
to) the EELT envelope.  Further investigation showed that most of
these were lower luminosity giants.  Hence, I marked these relative
faint giants with green crosses and all other giants with black
crosses.  See also Figure~\ref{fig:cmd}.  I discuss the choice of the
limit for this sample selection criterion in
Section~\ref{sec:strategy}.  For the moment, I analyze
Figure~\ref{fig:muk} from the standpoint that all 22 giants (i.e.,
both black and green) are eliminated.

This leaves a total of 88 planets.  As can be seen from the right panel,
there are 7 non-giant hosts that lie well outside the EELT envelope, but all the
remaining 81 planets will be accessible to Keck before 2030 or to EELT
at first light, assuming that these estimated separations and contrast
ratios are correct (see Section~\ref{sec:strategy}).  And of these 81,
only 11 will require EELT.  This means that, assuming sufficient
Keck time is available, the AO observations required for a mass function
measurement can be ``mostly complete'' before EELT first light.

Figure~\ref{fig:cmd} is a $[(V-I),I]_{s,0}$ color magnitude diagram
(CMD) of the source stars, broken down according to Prime/Subprime
(circles vs.\ stars) and low/high mass ratio (red vs.\ blue).  While
the Prime and Subprime fields contribute about equally overall (58
vs.\ 52), the Subprime fields contribute a far higher proportion of
high-mass-ratio planets (37 vs.\ 15). The Subprime fields have a 6.5
times larger footprint than the Prime fields, but consume only about
70\% as much observing time.  At the time that the KMT strategy was
originally being debated, \citet{henderson14} already noted that there
was trade-off between good sensitivity to a broad range of planet mass
ratios from a wide area survey and the best sensitivity to low
mass-ratio planets from a more intensive survey of a narrow area.
Ultimately, KMT elected to follow OGLE in adopting a balance of the
two approaches.  By contrast, the {\it Roman} satellite has a
purely narrow-angle (low-mass-ratio planet) strategy.

The above numbers confirm the predictions of \citet{henderson14}.
Indeed, the analysis of \citet{kb191216} (their Figure~20) already made
the same point based on a subset of the 2016--2019 AnomalyFinder sample.
The issue is important in the present context because a
well-sampled broad range of mass ratios will enable one to better
disentangle the evolution of peak planet mass from
the overall frequency of planets, both as a function of host mass.

\section{{Strategy}
  \label{sec:strategy}}

Given the very large number of mass measurements that are required to
make even this initial planet-mass-function measurement, the key
immediate issue is to recognize the importance of obtaining a
large statistical sample.  My impression is that the basic driver
for most work in this field to date has been, first to establish the
method, and second to more deeply investigate individual events
that are of specific scientific interest for one reason or another.
Each individual event requires a similar order of effort as the journal
article that documented the original discovery of the planet.  And there
have been no more than two dozen such measurements during the
past decade, compared to the order 70 that I am calling for during the
next 3 years.  So, the first point is just to recognize that each
mass measurement is important in its own right independent of whether,
by itself, it throws light on anything else.

Second, while the overall goal is to obtain a ``complete sample''
(or at least ``as complete as possible''), the process of obtaining
this sample will be considerably facilitated by ordering the measurements
according to certain principles.

\subsection{{Two Main Classes: Planets With/Without $\mu_\rel$ Measurements}
  \label{sec:twoclasses}}

The key issue is the division of events between those with and without
light-curve based measurements of $\mu_\rel$.  The first are ``preferred''
for three reasons that are well known, as well as a fourth reason that
is less widely understood.

The first well-known reason is that the light-curve based $\mu_\rel$
measurement gives a definite prediction of the source-lens separation
at the time of AO observation, which in turn enables a reasonable
estimate of whether the lens can be separately resolved as a function
of its brightness.  And hence, of whether the observations have a
``reasonable chance'' of success.

The second is that a non-detection then has a definite cause, i.e.,
faint lens (rather than inadequate separation), which then informs the
decision about when (or with what telescope) to re-observe in the
case of failure.

The third is that the mere detection of an ``additional star'' at the
expected separation is strong evidence that it is the lens.  So, no
additional confirmation is generally necessary.  Of course, it is
possible in principle that the lens is too faint to see, and that
either the source or the lens itself happens to have a companion at
just the right separation.  However, to date, acceptance of this
low-probability risk has been regarded as just the ``cost of doing
business'' in this field.  And this orientation is even more warranted
in the context of a program aimed at gaining a statistical sample, for
which the goal is to minimize errors, not absolutely eliminate them.

The fourth reason, which is less well understood, is that the mere
fact that $\mu_\rel$ is unmeasured makes the Bayesian estimate of the
lens brightness (not just its separation) less reliable.  That is,
when one looks at Figure~\ref{fig:muk} and sees that a particular
event (at its predicted separation) lies 2 mag below the envelope
function, one may be imbued with confidence because even if the
Bayesian lens flux estimate proves too optimistic by a magnitude or
so, the observation should still be successful.  However, this
confidence is based on different intrinsic logic for events with and
without $\mu_\rel$ measurements.

If $\mu_\rel$ is measured, then so is
$\mu_\rel t_\e =\theta_\e=\sqrt{\kappa M\pi_\rel}$.
This means that all simulated events that survive the Bayesian priors
have masses, $M$, and distances, $D_L$, that approximately obey this
$\theta_\e$ constraint.  Thus, the Bayesian estimate of $K_{L,0}$
derives from one particular realization of this constraint.  The actual
lens may have a smaller $M$ than this particular $(M,D_L)$ pair, in which
case it will be dimmer than the Bayesian estimate assumed.  However,
if so, it will also have $\pi_\rel =\theta_\e^2/\kappa M$ that is proportionately
larger, making it closer than assumed, which will increase the flux,
partially compensating for the reduced luminosity.  The two effects cannot
mutually cancel one another, otherwise the entire method would fail.
However, as shown in Figures~3 and 5 of \citet{masada}, $K$-band luminosity
does strictly scales as $L_K\propto M^2$ over a broad range of M dwarf masses:
$0.13\la M/M_\odot\la 0.4$, which can lead to an extreme degeneracy
between lens mass and distance.  See Figures~1 and 2 of \citet{masada}
for two pronounced examples, namely OGLE-2005-BLG-071 and OGLE-2012-BLG-0950.
In fact, the only reason that these degeneracies were broken in these
two cases was because there was additional information on parallax from
the light curve.  See Figure~6 of \citet{masada}.  This dependence on the
parallax measurement had not been noticed in the original papers because
the authors had not asked about the result in the absence of a
parallax measurement.  Rather, they incorporated parallax from the outset.

While from the standpoint of making a precise mass measurement, this
degeneracy can be a troubling nuisance, by the same token, it increases
the robustness of the expected flux estimate, and hence the reliability of
the expectation that the lens and source can be resolved.

However, nothing like this applies to events with no $\mu_\rel$ (and
hence, no $\theta_\e$) measurement.  The lens may have lower mass and
lower distance than anticipated, just as in the measured $\mu_\rel$
case, which would tend to mutually compensate.  However, because $\theta_\e$
is unconstrained, the lens may also have lower mass and higher
distance, which would compound the problem.  That is, the Bayesian $K_{0,L}$
estimates are much less robust.

In sum, mass measurements of planetary events without $\mu_\rel$
measurements are (1) more likely to fail, (2) much more difficult to
interpret if they do fail because there are two potential reasons for
the failure rather than one, and (3) very likely to require
confirmation by a second epoch that can distinguish putative lens
detections from other objects like companions to the source or to the
lens itself.

\subsection{{To Include or Not to Include}
  \label{sec:include}}

Just to list these issues implicitly raises the question of whether
the non-$\mu_\rel$ planets should be included in the sample, or if they
are ultimately included, whether their observations should not be
deferred to a later date than the planets with light-curve based $\mu_\rel$
measurements, in order to enhance the probability of success due to
greater lens-source separation.

These two question must be addressed before deciding upon an observational
strategy.

The main advantage of the AnomalyFinder sample (over, e.g., previous
samples selected by eye) is that the selection can be objectively modeled,
so that, for any given property, e.g., planet/host mass ratio $q$ or
separation, $s$, the sensitivity to planets with this property can be
objectively assessed.  See, for example, \citet{ob160007}.  Almost
inevitably in astronomy, there are subsets of a given ``complete sample''
that get excluded for one reason or another, and if these subsets are
small, it can usually be argued that they affect the normalization in
an easily quantified way, but have no qualitatively important effect.
Such might be the case for the elimination of giant sources advocated
by \citet{2022prime}, and which I accepted as inevitable.  However,
of the 110 planets in full sample (including giants sources),
exactly half (55) have $\mu_\rel$ measurements, while the other half do not.
Hence, the elimination of non-$\mu_\rel$ planets would have to be much more
closely investigated, and perhaps systematically simulated, which would
be a major project, because it not clear, a priori, whether this would have
a differential effect on different categories of planets.

Another option might be to defer the non-$\mu_\rel$ planets.  The
telescope resources and human effort might be insufficient to quickly
complete the full-sample observations in any case.  So, why not leave
the events that would benefit most from longer wait times until last?
On the other hand, the non-$\mu_\rel$ planets are also just the ones
that may require second epoch AO observations to confirm their authenticity.
Thus, leaving them to the end would further delay the results.

A key experimental issue is that we simply have little or no
practical experience with mass measurements of non-$\mu_\rel$ planets.
The discussion I have given of potential practical problems, while
well-reasoned, might prove overblown.

\input tabyes
\input tabno

\subsection{{An Initial Approach}
  \label{sec:initial}}

Balancing all these considerations, I developed the following approach,
which can be followed at the outset and then modified based on initial
practical experience.

First, divide all non-giant-source planets into two categories;
(A) those with $\mu_\rel$ measurements, and (B) those that lack them.
Then, rank order each class by ``observability'' (defined explicitly below).
Finally, mix observations from the two classes like in an old-style
Chinese-restaurant menu, 2 from Column (A) to 1 from Column (B).

A pilot sample could then be quickly assembled that would allow one
to assess the viability of the various strategies discussed above.
We can anticipate that most of the Column (A) observations would be
successful, which would allow a systematic assessment of the accuracy
of the Bayesian estimates.  This would then serve as a basis of comparison
for the Column (B) observations, i.e., both their success rate
and the accuracy of the Bayesian estimates of those that were successful.

In this way, after a relatively small number of (e.g., 15) observations,
the level of challenges posed by the non-$\mu_\rel$ planets could be
judged against the problems (and extra simulation work) posed by excluding
them (or by deferring them).  If this initial test demonstrates that
the non-$\mu_\rel$ planets are simply too difficult to pursue, then
not much observing time will have been wasted on them.  Otherwise,
one could probe any emergent issues by modifying the Chinese-menu
selection as the observations accumulated.

Finally, I note that the entire issue of the possible inclusion of
lower giant-branch sources (green points in Figure~\ref{fig:muk})
does not arise in the context of this initial accumulation: all of these
lower-giant-source events would require EELT observations, in any case.

Qualitatively, ``observability'' means some combination of two things:
(1) a contrast ratio, $\Delta K$,  that is well under the envelope
function derived by \citet{2022prime}, so that the Bayesian estimate
can be substantially wrong without undermining the success of the
observation; and (2) relatively bright source and lens, so that
observations of modest duration can still be successful.  This
can be characterized by $K_\max\equiv \max(K_L,K_S)$.  For simplicity,
I report the dereddened versions of these quantities $\Delta K_0$,
and $K_{\max.\,0}$.

I constructed Tables~\ref{tab:with} and \ref{tab:without} by assembling
all the planetary events with Bayesian values of
$|\Delta K_0| \equiv |K_{L,0}-K_{S,0}|$ that are at least 1 mag inside the
Keck envelope shown in Figure~\ref{fig:muk}, and then rank ordering them
by $\max(K_{L,0},K_{S,0})$ .  These two numbers are in the two final columns
of these tables.

I emphasize that these rank orderings are not meant to be a prescription,
but rather as a guide to forming a practical strategy.  For example,
one might decide to accept the 1 mag limit for the $\mu_\rel$ planets,
but insist on a wider margin, say 1.5 mag, for the non-$\mu_\rel$ planets,
given the greater uncertainty of the Bayesian predictions that were
discussed above.  This would come at the cost of longer, on average,
exposure times.  Or as another example, one might employ a different
telescope, such as Subaru or Magellan, in place of Keck.  In this
case, the Tables would serve as a broad guide to choosing targets,
but the calculations would need to be redone based on different expected
FWHM at these telescopes.

\appendix
\section{Complete Tables of 2016--2019 AnomalyFinder Planets}
\label{sec:append}

\input tab2016

\input tab2017

\input tab2018

\input tab2019

\vfil\break\eject

\end{document}

%% file: author.tex
\author{\textsc{
Andrew Gould$^{1}$
}}

\affil{$^{1}$Department of Astronomy, Ohio State University, 140 W. 18th Ave., Columbus, OH 43210, USA}


%% file: tabyes.tex
\begin{deluxetable}{llrrcc}
\tablecolumns{8} \tablewidth{0pc}
\tablecaption{\textsc{Rank Ordered Planets WITH $\mu_\rel$} Measurement}
\tablehead{\colhead{Event Name} & \colhead{KMT Name} &
\colhead{$\Delta\theta$} &
\colhead{$\Delta K_0$} &
\colhead{$\Delta K_{\rm env}-|\Delta K_0|$} &
\colhead{max($K_{L,0},K_{S,0}$)} \cr
}
\startdata
OB181269 & KB182418 & 100 &$ -1.95$ & 2.01 & 16.72 \\
KB180029 & KB180029 &  40 &$ -0.89$ & 1.48 & 17.50 \\
OB160596 & KB161677 &  71 &$ -0.33$ & 3.29 & 17.54 \\
{\bf OB171434}$^A$ & KB170016 & 105 &$ -0.31$ & 3.72 & 17.59 \\
OB190960 & KB191591 & 132 &$ -2.18$ & 2.06 & 17.84 \\
KB170165 & KB170165 &  90 &$ -0.22$ & 3.62 & 17.97 \\
OB190468b,c& KB192696 &  48 &$ -1.53$ & 1.76 & 18.42 \\
KB181990 & KB181990 &  85 &$  2.73$ & 1.06 & 18.85 \\
KB190842 & KB190842 &  88 &$ -1.78$ & 2.04 & 18.85 \\
OB171375 & KB170078 &  47 &$ -1.81$ & 1.31 & 18.99 \\
{\bf OB161195}$^B$ & KB160372 & 130 &$  2.53$ & 1.71 & 19.56 \\
OB180962 & KB182071 &  67 &$  1.41$ & 2.17 & 19.71 \\
OB171237 & KB170422 &  70 &$  0.52$ & 3.09 & 19.98 \\
OB171099 & KB172336 &  77 &$  1.84$ & 1.85 & 20.44 \\
KB191042 & KB191042 & 100 &$  2.46$ & 1.51 & 21.14 \\
\hline
\enddata
\tablecomments{Event names are abbreviations for, e.g.,
 OGLE-2018-BLG-1269 or KMT-2018-BLG-2418.\\ 
A: $M_h =0.39\,M_\odot$, $M_p=7.9\,M_\oplus$ \citep{ob171434b}.\\
B: $M_h =0.62\,M_\odot$, $M_p=10\,M_\oplus$ \citep{ob161195b}.
}
\label{tab:with}
\end{deluxetable}

%% file: tabno.tex
\begin{deluxetable}{llrrcc}
\tablecolumns{8} \tablewidth{0pc}
\tablecaption{\textsc{Rank Ordered Planets WITHOUT $\mu_\rel$} Measurement}
\tablehead{\colhead{Event Name} & \colhead{KMT Name} &
\colhead{$\Delta\theta$} &
\colhead{$\Delta K_0$} &
\colhead{$\Delta K_{\rm env}-|\Delta K_0|$} &
\colhead{max($K_{L,0},K_{S,0}$)} \cr
}
\startdata
OB190954 & KB193289 & 112 &$  0.35$ & 3.76 & 17.06 \\
KB162321 & KB162321 &  81 &$  0.28$ & 3.46 & 17.41 \\
KB191552 & KB191552 &  35 &$  0.05$ & 1.79 & 17.64 \\
KB190253 & KB190253 &  52 &$  1.71$ & 1.68 & 18.24 \\
OB181126 & KB182064 &  46 &$  0.09$ & 2.91 & 18.62 \\
KB162397 & KB162397 &  59 &$ -0.41$ & 3.06 & 18.97 \\
OB161850 & KB161307 &  71 &$  2.16$ & 1.47 & 19.01 \\
KB182004 & KB182004 &  49 &$  1.88$ & 1.48 & 19.07 \\
OB190299 & KB192735 &  67 &$  0.84$ & 2.74 & 19.19 \\
OB181212 & KB182299 &  70 &$  2.42$ & 1.18 & 19.20 \\
OB181544 & KB180787 &  55 &$  1.63$ & 1.80 & 19.21 \\
OB191492 & KB193004 &  42 &$ -0.64$ & 1.96 & 19.27 \\
OB191470 & KB192814 &  54 &$  1.57$ & 1.84 & 19.34 \\
KB171194 & KB171194 &  56 &$  1.02$ & 2.42 & 19.49 \\
KB171057 & KB171057 &  55 &$  1.12$ & 2.30 & 19.55 \\
OB180740 & KB181822 &  60 &$ -2.36$ & 1.13 & 19.60 \\
OB161067 & KB161453 & 108 &$  2.83$ & 1.23 & 19.88 \\
KB162364 & KB162364 &  97 &$  1.77$ & 2.16 & 19.90 \\
KB161105 & KB161105 &  66 &$  2.51$ & 1.05 & 19.92 \\
OB180977 & KB180728 &  83 &$  2.48$ & 1.28 & 20.10 \\
OB161635 & KB160269 &  88 &$  1.11$ & 2.71 & 20.36 \\
OB161800 & KB160781 &  90 &$  2.77$ & 1.07 & 20.44 \\
KB171038 & KB171038 &  79 &$  2.54$ & 1.18 & 20.50 \\
KB192783 & KB192783 &  63 &$  1.96$ & 1.56 & 20.65 \\
KB191367 & KB191367 &  43 &$  1.37$ & 1.34 & 20.73 \\
\hline
\enddata
\tablecomments{Event names are abbreviations for, e.g.,
OGLE-2019-BLG-0954 or  KMT-2019-BLG-3289. 
}
\label{tab:without}
\end{deluxetable}

%% file: tab2016.tex
\begin{deluxetable}{llccrrrrl}
\tablecolumns{8} \tablewidth{0pc}
\tablecaption{\textsc{KMT AnomalyFinder Planets for 2016}}
\tablehead{\colhead{Event Name} & \colhead{KMT Name} &
\colhead{$\log q$} &
\colhead{$s$} &
\colhead{$K_{S,0}$} &
\colhead{$K_{L,0}$} &
\colhead{$\Delta K_{0}$} &
\colhead{$\mu_\rel$} &
\colhead{Reference}
}
\startdata
OB160007 &KB161991  &$-5.17$ & 2.83 & 12.03 & 18.54 &$   6.51$ &$  3.6$&   \citet{ob160007} \\
OB161195 &KB160372  &$-4.34$ & 0.99 & 17.03 & 19.56 &$   2.53$ &$  9.3$&   \citet{ob161195} \\
OB161850 &KB161307  &$-4.00$ & 0.80 & 16.85 & 19.01 &$   2.16$ &{\bf  5.1}&\citet{ob161850} \\
MB16319  &KB161816  &$-2.41$ & 0.82 & 16.57 & 22.47 &$   5.90$ &{\bf  7.8}&\citet{mb16319 } \\
MB16532  &KB160506  &$-2.39$ & 0.65 & 18.77 & 23.90 &$   5.13$ &$  2.1$&   \citet{ob161850} \\
KB161836 &KB161836  &$-2.35$ & 1.30 & 19.14 & 20.24 &$   1.10$ &{\bf  1.7}&\citet{kb161836} \\
MB16227  &KB160622  &$-2.03$ & 0.93 & 17.61 & 21.10 &$   3.50$ &$  4.9$&   \citet{mb16227 } \\
OB160596 &KB161677  &$-1.93$ & 1.08 & 17.54 & 17.21 &$  -0.33$ &$  5.1$&   \citet{ob160596} \\
KB162605 &KB162605  &$-1.92$ & 0.94 & 16.03 & 24.32 &$   8.29$ &$ 12.3$&   \citet{kb162605} \\
OB161190 &KB160113  &$-1.84$ & 0.60 & 18.43 & 18.04 &$  -0.39$ &$  1.9$&   \citet{ob161190} \\
OB161635 &KB160269  &$-1.59$ & 0.59 & 19.25 & 20.36 &$   1.11$ &{\bf  6.3}&\citet{ob161850} \\
\hline
KB161105 &KB161105  &$-5.19$ & 1.14 & 17.41 & 19.92 &$   2.51$ &{\bf  4.7}&\citet{kb170428} \\
OB161598 &KB160696  &$-3.19$ & 0.96 & 16.54 & 19.45 &$   2.91$ &{\bf  4.6}&\citet{ob161598} \\
KB162321 &KB162321  &$-2.91$ & 1.04 & 17.14 & 17.41 &$   0.28$ &{\bf  5.8}&\citet{ob161598} \\
OB161067 &KB161453  &$-2.84$ & 0.81 & 17.05 & 19.88 &$   2.83$ &{\bf  7.7}&\citet{ob161067} \\
OB161093 &KB161345  &$-2.84$ & 1.02 & 18.20 & 20.64 &$   2.44$ &$  1.6$&   \citet{ob161093} \\
KB162397 &KB162397  &$-2.40$ & 1.15 & 18.97 & 18.56 &$  -0.41$ &{\bf  4.2}&\citet{kb162397} \\
OB161800 &KB160781  &$-2.24$ & 0.69 & 17.68 & 20.44 &$   2.77$ &{\bf  6.4}&\citet{ob161598} \\
KB162364 &KB162364  &$-2.12$ & 1.17 & 18.13 & 19.90 &$   1.77$ &{\bf  6.9}&\citet{kb162397} \\
OB161227 &KB161089  &$-2.10$ & 3.68 & 12.41 & 23.64 &$  11.22$ &$  0.8$&   \citet{ob161227} \\
KB161397 &KB161089  &$-1.80$ & 1.68 & 15.80 & 20.25 &$   4.45$ &{\bf  3.0}&\citet{kb161397} \\
OB160263 &KB161515  &$-1.51$ & 4.72 & 14.52 & 22.68 &$   8.15$ &{\bf  4.2}&\citet{ob160263} \\
KB161107 &KB161107  &$-1.44$ & 0.35 & 12.48 & 23.68 &$  11.20$ &$  2.6$&   \citet{kb161107} \\
\hline
\enddata
\tablecomments{Event names are abbreviations for, e.g., KMT-2016-BLG-1991 and
  OGLE-2016-BLG-0007.
  Bold-faced values of $\bmu_\rel$ indicate Bayesian estimates.
}
\label{tab:all2016events}
\end{deluxetable}

%% file: tab2017.tex
\begin{deluxetable}{llccrrrrl}
\tablecolumns{8} \tablewidth{0pc}
\tablecaption{\textsc{KMT AnomalyFinder Planets for 2017}}
\tablehead{\colhead{Event Name} & \colhead{KMT Name} &
\colhead{$\log q$} &
\colhead{$s$} &
\colhead{$K_{S,0}$} &
\colhead{$K_{L,0}$} &
\colhead{$\Delta K_{0}$} &
\colhead{$\mu_\rel$} &
\colhead{Reference}
}
\startdata
KB170428 &KB170428  &$-4.30$ & 0.88 & 18.05 & 20.45 &$   2.41$ &{\bf  3.5}&\citet{kb170428} \\
OB171434 &KB170016  &$-4.24$ & 0.98 & 17.59 & 17.29 &$  -0.31$ &$  8.1$&   \citet{ob171434} \\
OB170482 &KB170084  &$-3.87$ & 1.07 & 17.62 & 21.58 &$   3.96$ &{\bf  2.7}&\citet{ob170482} \\
KB170165 &KB170165  &$-3.87$ & 0.95 & 17.97 & 17.74 &$  -0.22$ &$  6.9$&   \citet{kb170165} \\
OB170406 &KB170243  &$-3.16$ & 1.13 & 14.35 & 19.12 &$   4.76$ &$  5.8$&   \citet{ob170406} \\
OB171777 &KB170282  &$-2.86$ & 0.72 & 18.15 & 26.43 &$   8.29$ &$  0.4$&   \citet{ob171777} \\
OB170640 &KB171726  &$-2.31$ & 0.61 & 13.42 & 21.01 &$   7.59$ &{\bf  7.2}&\citet{ob171777} \\
OB171237 &KB170422  &$-2.10$ & 1.04 & 19.46 & 19.98 &$   0.52$ &$  5.4$&   \citet{ob171777} \\
OB171275 &KB170314  &$-2.06$ & 1.09 & 15.74 & 19.59 &$   3.85$ &{\bf  6.7}&\citet{ob171777} \\
OB171049 &KB170370  &$-2.02$ & 1.32 & 16.25 & 19.37 &$   3.12$ &$  6.7$&   \citet{ob171049} \\
OB171375 &KB170078  &$-1.88$ & 0.84 & 18.99 & 17.18 &$  -1.81$ &$  3.6$&   \citet{kb162397} \\
OB171522 &KB170460  &$-1.80$ & 0.95 & 19.13 & 25.70 &$   6.57$ &$  3.2$&   \citet{ob171522} \\
\hline
KB171194 &KB171194  &$-4.58$ & 0.81 & 18.47 & 19.49 &$   1.02$ &{\bf  4.3}&\citet{kb170428} \\
KB171003 &KB171003  &$-4.37$ & 0.91 & 16.84 & 21.17 &$   4.33$ &{\bf  3.3}&\citet{kb170428} \\
OB171806 &KB171021  &$-4.35$ & 0.86 & 17.92 & 20.58 &$   2.66$ &{\bf  1.8}&\citet{kb170428} \\
OB171691 &KB170752  &$-4.01$ & 1.00 & 16.58 & 20.47 &$   3.89$ &$  5.7$&   \citet{ob171691} \\
KB170849 &KB170849  &$-4.00$ & 1.80 & 14.20 & 22.14 &$   7.94$ &$  2.8$&   \citet{kb170849} \\
KB171057 &KB171057  &$-3.92$ & 0.92 & 18.43 & 19.55 &$   1.12$ &{\bf  4.2}&\citet{kb170849} \\
OB170364 &KB171396  &$-3.34$ & 1.50 & 17.56 & 20.41 &$   2.85$ &$  6.7$&   \citet{kb170849} \\
KB172331 &KB172331  &$-2.89$ & 1.03 & 18.23 & 20.95 &$   2.72$ &$  1.9$&   \citet{kb170849} \\
KB171146 &KB171146  &$-2.70$ & 0.73 & 17.97 & 20.92 &$   2.94$ &{\bf  5.1}&\citet{kb171146} \\
KB172509 &KB172509  &$-2.36$ & 0.92 & 18.71 & 20.32 &$   1.60$ &$  1.3$&   \citet{kb172509} \\
KB171038 &KB171038  &$-2.28$ & 0.85 & 17.96 & 20.50 &$   2.54$ &{\bf  6.1}&\citet{kb171146} \\
OB171099 &KB172336  &$-2.19$ & 1.14 & 18.60 & 20.44 &$   1.84$ &$  5.9$&   \citet{kb172509} \\
OB171140 &KB171018  &$-2.14$ & 0.87 & 13.75 & 22.02 &$   8.27$ &$  4.1$&   \citet{ob171140} \\
KB172197 &KB172197  &$-1.72$ & 0.72 & 17.82 & 21.13 &$   3.32$ &$  2.0$&   \citet{kb172197} \\
\hline
\enddata
\tablecomments{Event names are abbreviations for, e.g.,
  KMT-2017-0428 or OGLE-2017-BLG-1434.
  Bold-faced values of $\bmu_\rel$ indicate Bayesian estimates.
}
\label{tab:all2017events}
\end{deluxetable}

%% file: tab2018.tex
\begin{deluxetable}{llccrrrrl}
\tablecolumns{8} \tablewidth{0pc}
\tablecaption{\textsc{KMT AnomalyFinder Planets for 2018}}
\tablehead{\colhead{Event Name} & \colhead{KMT Name} &
\colhead{$\log q$} &
\colhead{$s$} &
\colhead{$K_{S,0}$} &
\colhead{$K_{L,0}$} &
\colhead{$\Delta K_{0}$} &
\colhead{$\mu_\rel$} &
\colhead{Reference}
}
\startdata
OB180977 &KB180728  &$-4.38$ & 0.88 & 17.62 & 20.10 &$   2.48$ &{\bf  6.9}&\citet{ob180977} \\
OB181185 &KB181024  &$-4.17$ & 0.96 & 17.34 & 21.02 &$   3.68$ &$  5.1$&   \citet{ob181185} \\
OB181126 &KB182064  &$-4.13$ & 0.85 & 18.53 & 18.62 &$   0.09$ &{\bf  3.8}&\citet{ob180932} \\
OB180506 &KB180835  &$-4.07$ & 0.86 & 13.56 & 18.90 &$   5.33$ &{\bf  8.1}&\citet{ob180977} \\
KB181025 &KB181025  &$-4.03$ & 0.95 & 17.91 & 21.72 &$   3.82$ &{\bf  8.6}&\citet{kb181025} \\
OB180532 &KB181161  &$-4.01$ & 1.01 & 19.48 & 17.28 &$  -2.20$ &$  3.6$&   \citet{ob180532} \\
OB180516 &KB180808  &$-3.89$ & 1.00 & 16.98 & 20.26 &$   3.28$ &{\bf  5.0}&\citet{ob180977} \\
OB180596 &KB180945  &$-3.74$ & 0.51 & 13.81 & 21.26 &$   7.45$ &$  4.1$&   \citet{ob180596} \\
OB180383 &KB180900  &$-3.67$ & 2.45 & 15.08 & 23.69 &$   8.61$ &$  3.1$&   \citet{ob180383} \\
KB182004 &KB182004  &$-3.43$ & 1.06 & 17.19 & 19.07 &$   1.88$ &{\bf  4.1}&\citet{ob180932} \\
OB181269 &KB182418  &$-3.24$ & 1.12 & 16.72 & 14.77 &$  -1.95$ &$  8.3$&   \citet{ob181269} \\
OB180932 &KB182087  &$-2.92$ & 0.54 & 13.37 & 18.78 &$   5.41$ &$  6.2$&   \citet{ob180932} \\
OB181212 &KB182299  &$-2.91$ & 1.45 & 16.77 & 19.20 &$   2.42$ &{\bf  5.8}&\citet{ob180932} \\
OB180567 &KB180890  &$-2.91$ & 1.81 & 14.05 & 21.63 &$   7.58$ &$  3.2$&   \citet{ob180567} \\
KB180748 &KB180748  &$-2.69$ & 0.94 & 16.32 & 23.87 &$   7.55$ &$  9.2$&   \citet{ob180748} \\
OB180962 &KB182071  &$-2.62$ & 1.25 & 18.30 & 19.71 &$   1.41$ &$  5.6$&   \citet{ob180567} \\
OB181367 &KB180914  &$-2.48$ & 0.57 & 17.24 & 20.83 &$   3.59$ &{\bf  6.2}&\citet{ob180932} \\
OB181011 &KB182122  &$-2.02$ & 0.75 & 16.41 & 22.21 &$   5.80$ &$  2.8$&   \citet{ob181011} \\
OB181700 &KB182330  &$-2.00$ & 1.01 & 18.46 & 20.73 &$   2.27$ &$  3.1$&   \citet{ob181700} \\
OB181647 &KB182060  &$-2.00$ & 1.43 & 18.40 & 24.04 &$   5.63$ &$  0.6$&   \citet{ob180932} \\
OB181011 &KB182122  &$-1.82$ & 0.58 & 16.41 & 22.21 &$   5.80$ &$  2.8$&   \citet{ob181011} \\
OB181544 &KB180787  &$-1.72$ & 0.50 & 17.58 & 19.21 &$   1.63$ &{\bf  4.6}&\citet{ob180932} \\
KB182718 &KB182718  &$-1.71$ & 1.38 & 19.42 & 17.44 &$  -1.98$ &{\bf  1.9}&\citet{ob180932} \\
\hline
KB180029 &KB180029  &$ 4.74$ & 1.00 & 17.50 & 16.61 &$  -0.89$ &$  3.3$&   \citet{kb180029} \\
OB180298 &KB181354  &$-3.71$ & 0.96 & 15.80 & 18.85 &$   3.05$ &$  4.8$&   \citet{ob180298} \\
KB181996 &KB181996  &$-2.82$ & 1.46 & 14.65 & 18.69 &$   4.04$ &{\bf  4.1}&\citet{kb181996} \\
KB182602 &KB182602  &$-2.78$ & 1.18 & 14.49 & 18.17 &$   3.68$ &{\bf  2.9}&\citet{ob180298} \\
OB181428 &KB180423  &$-2.76$ & 1.42 & 14.70 & 20.23 &$   5.53$ &$  5.6$&   \citet{ob181428} \\
OB181119 &KB181870  &$-2.74$ & 0.64 & 17.48 & 19.80 &$   2.31$ &{\bf  4.0}&\citet{ob180298} \\
KB180087 &KB180087  &$-2.67$ & 2.17 & 12.31 & 23.49 &$  11.18$ &{\bf 10.8}&\citet{ob180298} \\
OB180799 &KB181741  &$-2.60$ & 1.13 & 14.59 & 19.60 &$   5.01$ &{\bf  2.3}&\citet{ob180799} \\
KB180030 &KB180030  &$-2.56$ & 1.58 & 12.44 & 19.88 &$   7.44$ &{\bf  4.9}&\citet{ob180298} \\
KB181976 &KB181976  &$-2.50$ & 1.23 & 15.92 & 18.87 &$   2.94$ &{\bf  4.6}&\citet{kb181996} \\
KB181292 &KB181292  &$-2.45$ & 1.36 & 11.89 & 15.38 &$   3.49$ &$  7.3$&   \citet{kb181292} \\
KB181990 &KB181990  &$-2.45$ & 0.96 & 16.12 & 18.85 &$   2.73$ &$  7.1$&   \citet{kb181990} \\
OB180740 &KB181822  &$-2.34$ & 1.26 & 19.60 & 17.24 &$  -2.36$ &{\bf  5.0}&\citet{ob180740} \\
KB180247 &KB180247  &$-2.15$ & 1.12 & 17.45 & 21.39 &$   3.94$ &$  8.7$&   \citet{ob180298} \\
\hline
\enddata
\tablecomments{Event names are abbreviations for, e.g.,
  KMT-2018-0728 or OGLE-2018-BLG-0977.
  Bold-faced values of $\bmu_\rel$ indicate Bayesian estimates.
}
\label{tab:all2018events}
\end{deluxetable}

%% file: tab2019.tex
\begin{deluxetable}{llccrrrrl}
\tablecolumns{8} \tablewidth{0pc}
\tablecaption{\textsc{KMT AnomalyFinder Planets for 2019}}
\tablehead{\colhead{Event Name} & \colhead{KMT Name} &
\colhead{$\log q$} &
\colhead{$s$} &
\colhead{$K_{S,0}$} &
\colhead{$K_{L,0}$} &
\colhead{$\Delta K_{0}$} &
\colhead{$\mu_\rel$} &
\colhead{Reference}
}
\startdata
OB191053 &KB191504  &$-4.90$ & 1.41 & 17.31 & 19.43 &$   2.11$ &$  3.9$&   \citet{ob191053} \\
KB190253 &KB190253  &$-4.39$ & 0.93 & 16.53 & 18.24 &$   1.71$ &{\bf  4.7}&\citet{ob180977} \\
KB190842 &KB190842  &$-4.39$ & 0.98 & 18.85 & 17.07 &$  -1.78$ &$  8.0$&   \citet{kb190842} \\
OB191470 &KB192814  &$-2.41$ & 1.11 & 17.76 & 19.34 &$   1.57$ &{\bf  4.9}&\citet{ob191470} \\
OB191492 &KB193004  &$-3.75$ & 0.90 & 19.27 & 18.63 &$  -0.64$ &{\bf  3.8}&\citet{ob180977} \\
KB190953 &KB190953  &$-3.75$ & 0.74 & 16.08 & 21.45 &$   5.37$ &{\bf  7.0}&\citet{ob180977} \\
KB192974 &KB192974  &$-3.21$ & 0.85 & 17.16 & 19.96 &$   2.81$ &{\bf  5.7}&\citet{kb192974} \\
KB191042 &KB191042  &$-3.20$ & 1.02 & 18.68 & 21.14 &$   2.46$ &$  9.1$&   \citet{kb192974} \\
KB191953 &KB191953  &$-2.71$ & 2.51 & 17.68 & 21.20 &$   3.52$ &$  5.7$&   \citet{kb191953} \\
KB191552 &KB191552  &$-2.31$ & 0.78 & 17.59 & 17.64 &$   0.05$ &{\bf  3.2}&\citet{kb192974} \\
OB191180 &KB191912  &$-2.44$ & 1.87 & 16.72 & 19.52 &$   2.80$ &$  5.9$&   \citet{ob191180} \\
OB190954 &KB193289  &$-1.76$ & 0.74 & 16.71 & 17.06 &$   0.35$ &$>10.2$&   \citet{kb181996} \\
\hline
OB190960 &KB191591  &$-4.87$ & 1.00 & 17.84 & 15.66 &$  -2.18$ &$ 12.0$&   \citet{ob190960} \\
KB191806 &KB191806  &$-4.72$ & 0.94 & 19.05 & 18.68 &$  -0.37$ &{\bf  1.1}&\citet{kb170428} \\
KB191367 &KB191367  &$-4.30$ & 0.94 & 19.36 & 20.73 &$   1.37$ &{\bf  3.9}&\citet{kb170428} \\
KB191216 &KB191216  &$-3.62$ & 1.11 & 19.03 & 18.65 &$  -0.37$ &$\bf  2.4$&   \citet{kb191216} \\
KB190298 &KB190298  &$-2.53$ & 1.85 & 16.11 & 18.92 &$   2.81$ &{\bf  5.3}&\citet{kb191216} \\
KB192783 &KB192783  &$-2.48$ & 0.81 & 18.69 & 20.65 &$   1.96$ &{\bf  5.7}&\citet{kb191216} \\
OB190468b&KB192696  &$-2.46$ & 0.85 & 18.42 & 16.90 &$  -1.53$ &$  4.4$&   \citet{ob190468} \\
OB190679 &KB192688  &$-2.36$ & 2.18 & 12.68 & 18.74 &$   6.06$ &{\bf  6.2}&\citet{kb191216} \\
OB190362 &KB190075  &$-2.13$ & 0.90 & 16.15 & 18.91 &$   2.76$ &$  6.9$&   \citet{ob190362} \\
OB190249 &KB190109  &$-2.12$ & 0.54 & 14.90 & 17.76 &$   2.86$ &$  2.2$&   \citet{kb191216} \\
OB190299 &KB192735  &$-2.00$ & 0.99 & 18.35 & 19.19 &$   0.84$ &{\bf  6.1}&\citet{kb172509} \\
OB190468c&KB192696  &$-1.98$ & 0.72 & 18.42 & 16.90 &$  -1.53$ &$  4.4$&   \citet{ob190468} \\
\hline
\enddata
\tablecomments{Event names are abbreviations for, e.g.,
  KMT-2019-1504 or OGLE-2019-BLG-1053.
  Bold-faced values of $\bmu_\rel$ indicate Bayesian estimates.
}
\label{tab:all2019events}
\end{deluxetable}